\documentclass{aa}
\usepackage{graphicx}
\usepackage{txfonts}
\usepackage{xcolor}
\usepackage{placeins}
\usepackage{amsmath}
\usepackage{amssymb}
\usepackage{gensymb}
\usepackage{hyperref}
\usepackage[normalem]{ulem}

\begin{document}
\title{Statistical Properties of Ion-scale Current Sheets Embedded within Heliospheric Current Sheets Near the Sun}
\titlerunning{Ion-scale current sheets within near-Sun HCSs}
\authorrunning{D. Choi et al.}

\author{Dooyoung Choi\inst{1}
\and Dae-Young Lee\inst{1}
\and Kyung-Chan Kim\inst{1}
\and Sung Jun Noh\inst{2,3}
\thanks{Corresponding author: \email{sjnoh@chungbuk.ac.kr}}}

\institute{Department of Astronomy and Space Science, Chungbuk National University, Chungbuk 28644, Korea
\and Department of Earth Science Education, Chungbuk National University, Chungbuk 28644, Korea
\and New Mexico Consortium, Los Alamos, NM, USA}

\date{}
\abstract
{Heliospheric current sheets (HCSs) near the Sun contain magnetic and plasma structures spanning a wide range of scales. Ion-scale current sheets (ICSs) constitute an important population of small-scale structures embedded within HCSs. However, their statistical properties and physical significance remain poorly understood.}
{We aim to characterize the statistical properties of ICSs embedded within HCSs exhibiting flow-jet signatures, including their thicknesses, crossing durations, current densities, magnetic shear angles, and orientations. We further investigate the potential relationship between these ICSs and their much larger-scale parent HCSs.}
{We selected five HCS crossing events observed by Parker Solar Probe at heliocentric distances of 0.068--0.078 au. Embedded ICSs were identified using a rigorous multistep procedure that combined the partial variance of increments (PVI) technique with one-dimensional Harris-sheet fitting applied to high-resolution magnetic-field measurements in a local hybrid-LMN coordinate system. This procedure yielded a catalog of 1,964 ICSs for the subsequent statistical analysis.}
{We obtained the following principal findings. (i) ICSs are abundant, with a mean detection rate of 11.3 per minute, while their cumulative crossing durations occupy only 0.4\% of the total HCS crossing intervals. They exhibit no systematic preference for particular locations within their parent HCSs. (ii) The ICS thickness distribution is heavily concentrated near the ion inertial length \(d_{i}\) with a median of 0.82\(d_{i}\), followed by a fast decrease toward larger thicknesses. (iii) The ICSs show no strong preferential alignment with their parent HCSs. The median acute angle between the ICS and parent-HCS normal axes is 61.3$^\circ$, close to the 60$^\circ$ geometric reference expected for isotropically distributed unoriented three-dimensional axes. (iv) The median magnetic shear across ICSs is relatively large, $\sim$130.9$^\circ$, when estimated from detrended magnetic fields.}
{Our results suggest that HCSs possess complex internal structures containing numerous ICSs, rather than simply fragmenting into a series of approximately parallel current layers. The ICSs appear to occur intermittently within their parent HCSs, with orientations that are broadly consistent with a random three-dimensional distribution.}
\maketitle

\section{Introduction}\label{sec:1}

The heliospheric current sheet (HCS) is a large-scale magnetic boundary separating opposite magnetic polarities in the solar wind \citep{Smith2001} and has been observed over a wide range of heliocentric distances \citep{Hoeksema1995,Choi2025}. Near the Sun, Parker Solar Probe (PSP) observations have revealed HCSs containing plasma sheet structures, reconnection exhausts, flux rope-like structures, and strong magnetic fluctuations \citep{Szabo2020,Phan2020,Phan2021,Liewer2024,Lee2026a}. These observations indicate that HCSs can possess complex internal structures rather than exhibiting a single, smooth magnetic-field reversal.

Smaller-scale current sheets (CSs) are also commonly observed in the ambient solar wind. Previous observational and numerical studies have identified ion- and kinetic-scale CSs associated with intermittent magnetic-field variations, enhanced current densities, and solar-wind turbulence \citep{Perri2012,Osman2012,Franci2015,Lotekar2022,Vasko2022,Eriksson2022}. In particular, PSP observations have revealed small-scale CSs and associated magnetic structures in the near-Sun solar wind, including regions near HCS crossings \citep{Fargette2021}. The high-cadence magnetic-field measurements provided by PSP offer an important opportunity to resolve these short-duration structures in the near-Sun environment.

Small-scale CSs embedded within HCSs have received increasing attention, but their statistical properties and relationship to their parent HCSs remain poorly understood. \citet{Eriksson2022,Eriksson2024} investigated multiscale current sheets associated with magnetic reconnection in the solar wind at 1 au and near the Sun, respectively. Although both studies identified ion-scale current sheets (ICSs) and discussed their possible association with the HCS, their event selection was based on reconnection exhaust signatures in the ambient solar wind rather than on current sheets embedded within independently identified HCS intervals. Consequently, neither study systematically examined the population of ICSs specifically embedded within HCSs. \citet{Phan2024} identified five small-scale CSs accompanied by flow jets embedded within an HCS. Their thicknesses range from $\sim$20 to 2,000 ion inertial lengths. \citet{Lee2026b} recently reported twelve ICSs with thicknesses of a few ion inertial lengths, closely clustered within a narrow jet-flow shear layer of a reconnecting HCS near the Sun. Their study focused on the magnetic morphology of individual ICSs, including bipolar transverse-field signatures, bifurcated structures, and rapid magnetic fluctuations.

In the present work, we conduct a comprehensive statistical analysis of a large population of ICSs identified within HCSs near the Sun. We identify ICSs within five manually verified HCS crossings exhibiting large-scale reconnection-jet-like flow signatures, observed by PSP at heliocentric distances of 0.068--0.078 au. We characterize their detection rates, locations within parent HCSs, thicknesses, crossing durations, current densities, magnetic shear angles, and relative orientations with respect to the parent-HCS normal directions.

We used magnetic field measurements from FIELDS \citep{Bale2016} and particle measurements from the SWEAP instrument suite \citep{Kasper2016} on board the PSP. The SWEAP suite includes SPAN-E \citep{Whittlesey2020} and SPAN-I \citep{Livi2022}, which provide electron pitch-angle distributions and proton moments, respectively. Full-cadence FIELDS magnetic field data were used to resolve the embedded-ICS structure, while SPAN-I proton data were used to estimate the proton inertial length, relative crossing speed, and normalized current density.

\section{Parent HCS sample}\label{sec:2}

We selected five manually verified HCS crossings exhibiting large-scale flow-jet signatures at heliocentric distances of 0.068--0.078 au. The parent-HCS crossings and their boundaries were identified based on changes in the suprathermal-electron strahl direction and large-scale magnetic-polarity reversal. Associated plasma signatures were then examined, including plasma-flow signatures in a parent-HCS local boundary-normal (LMN) coordinate system and comparisons with the Walén condition \citep{Paschmann1986} across the candidate exhaust boundaries. These provide suitable intervals for examining ICSs embedded within HCSs near the Sun, although they do not necessarily represent all HCS crossings in this region.

\begin{figure*}[!t]
\centering
\includegraphics[width=\textwidth]{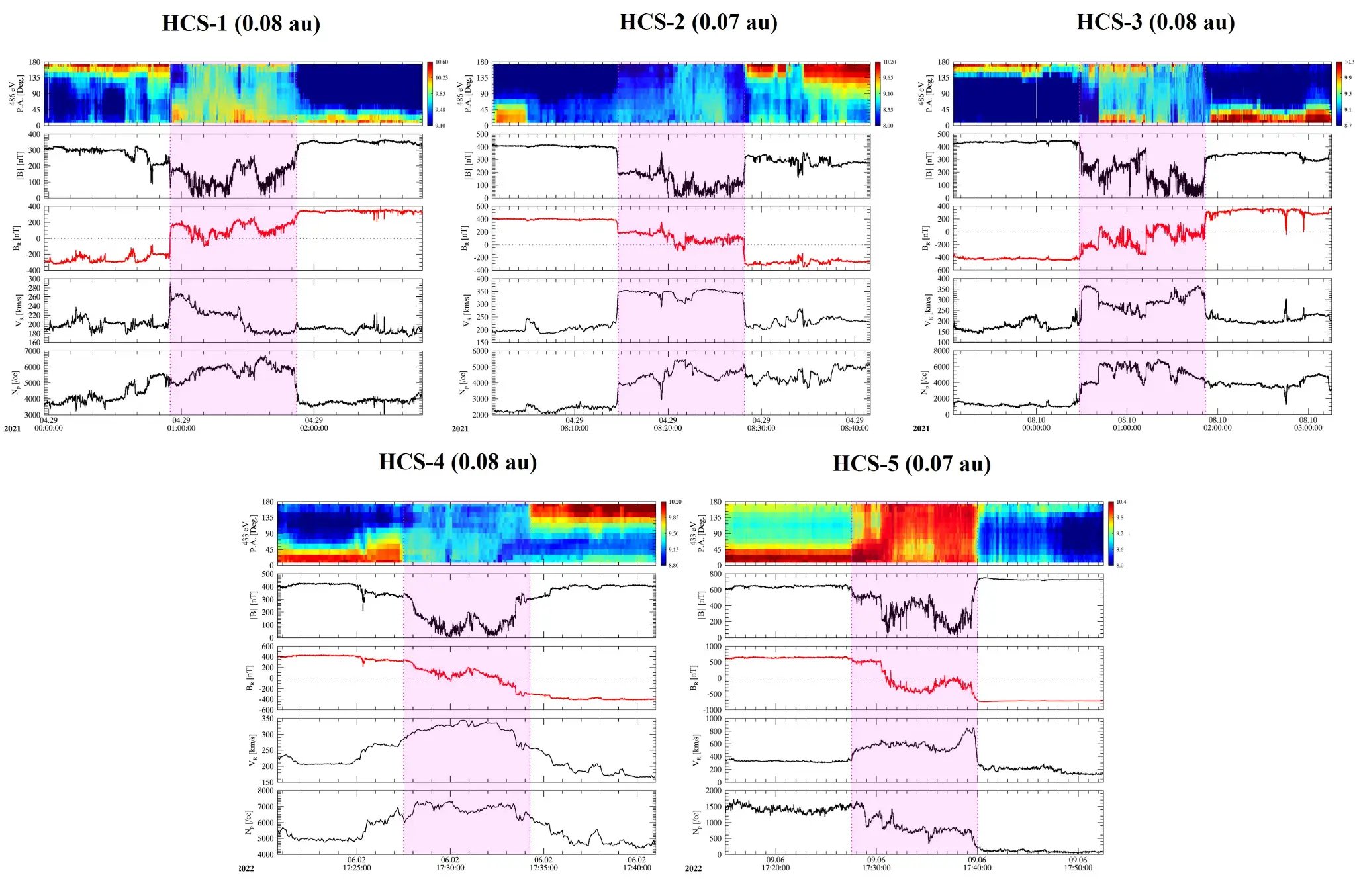}
\caption{Overview of the five parent-HCS crossings. Electron strahl pitch-angle distributions, magnetic field magnitude and radial component, radial solar wind speed, and proton density provide the observational context. The magenta shaded regions indicate the parent-HCS intervals used for the normalized ICS positions and exposure times.}
\label{Fig1}
\end{figure*}

Figure~\ref{Fig1} shows the electron strahl pitch-angle distributions, magnetic-field magnitude and radial component, radial solar-wind speed, and proton density for the five HCSs, hereafter referred to as HCS-1 to HCS-5. Together, these measurements reveal a clear reversal of field polarity across sector boundaries, proton-density variations over the HCS crossing intervals, and antisunward-directed flow jets, consistent with reconnection at X-lines located sunward of PSP. The leading and trailing boundaries of each HCS crossing used in the present analysis are also marked in the figure.

All five HCS crossings have been reported in previous PSP studies. HCS-1 through HCS-3 correspond to near-Sun HCS intervals identified during Encounters 8 and 9 by \citet{Huang2023}. HCS-1 was further examined by \citet{Wu2026}, who reported reconnection-exhaust and high-density-jet signatures during this crossing. HCS-2 was also identified as a reconnecting HCS by \citet{Phan2022} and \citet{Zhuo2024}. The Encounter 12 interval containing HCS-4 was examined by \citet{AkhavanTafti2024}, while HCS-5 was examined in detail by \citet{Phan2025}, who characterized it as an energetic and asymmetric reconnecting HCS.

For each parent HCS, the normal direction, \(N_{\mathrm{HCS}}\), was determined from the normalized cross product of the mean magnetic-field vectors in two external intervals immediately preceding and following the crossing \citep[e.g.,][]{Phan2024}, each of duration \(T\), where \(T\) is the HCS crossing duration. The parent-HCS magnetic shear angle was defined as the angle between the mean magnetic field vectors in shorter external intervals of duration 0.3\(T\) immediately before and after the crossing. The longer external intervals were used to represent the large-scale orientation of the parent HCS, whereas the shorter intervals were used to characterize the magnetic shear immediately across the HCS boundaries. The parent-HCS normal directions were subsequently used as reference axes for comparison with the orientations of the embedded ICSs in Section~\ref{sec:3.2}.

Table~\ref{Tab1} summarizes the key parameters of the five HCSs. The crossing durations vary considerably, ranging from 6.75 min to 83.5 min, and all five events exhibit large magnetic shear angles ranging from 154.0$^\circ$ to 172.2$^\circ$.

\begin{table*}[!t]
\centering
\caption{Summary of the five selected parent-HCS crossings.}
\label{Tab1}
\begin{tabular}{ccccc}
\hline\hline
\shortstack{HCS\\ID} & \shortstack{Crossing\\start time} & \shortstack{Heliocentric\\distance [au]} & \shortstack{Duration\\{[min]}} & \shortstack{HCS shear\\angle [deg]} \\
\hline
1 & 2021.04.29. 00:55:00 & 0.077 & 57.00 & 172.2 \\
2 & 2021.04.29. 08:14:40 & 0.074 & 13.50 & 160.5 \\
3 & 2021.08.10. 00:28:00 & 0.076 & 83.50 & 154.0 \\
4 & 2022.06.02. 17:27:30 & 0.078 & 6.75 & 171.6 \\
5 & 2022.09.06. 17:27:30 & 0.068 & 12.50 & 167.9 \\
\hline
\end{tabular}
\end{table*}

\section{Ion-scale current sheet identification and statistical results}\label{sec:3}

\subsection{Identification and representative catalog construction}\label{sec:3.1}

For each of the five HCS intervals, we first located sharp magnetic transitions and then examined whether they could be consistently described by a current-sheet model. Because the detected transitions do not by themselves define the current-sheet boundaries, each candidate was examined using trial windows of different sizes. The identification procedure consisted of five steps:

(i) Locate candidate magnetic transitions by applying the partial variance of increments (PVI) technique \citep{Greco2008,Lotekar2022} to the original magnetic field data.

(ii) Estimate and subtract the background magnetic field for each analysis window.

(iii) Construct a local hybrid LMN coordinate system for each trial window and transform the detrended magnetic field into this coordinate system.

(iv) Fit the detrended magnetic field and corresponding current density profiles with a one-dimensional Harris-sheet model, and check whether the inferred parameters remain consistent as the analysis-window size changes.

(v) Retain well-fitted, stable structures, select one representative fit for each candidate, and remove duplicate detections.

Details of the whole procedure are described in the next paragraphs.

First, we identified candidate events that exhibit a significant magnetic change. Specifically, this was done by applying the lag-1 PVI to the original Radial-Tangential-Normal (RTN) magnetic field data. For each parent HCS, PVI was calculated according to

\begin{equation}PVI(t) = \left\lbrack \sum_{k = R,T,N}^{}\left( \frac{\Delta B_{k}(t)}{\sigma_{\Delta B_{k}}} \right)^{2} \right\rbrack^{1/2},\end{equation}
where \(\Delta B_{k}\) is the lag-1 magnetic-field increment and \(\sigma_{\Delta B_{k}}\) is the standard deviation of the corresponding valid increments calculated within the parent-HCS interval. Consecutive lag pairs with PVI $>$ 5 were grouped into one candidate cluster, and the largest PVI value in each cluster was used as the seed position.

Because a PVI cluster locates a sharp magnetic transition but does not define the current-sheet boundaries, we examined a sequence of trial windows around its seed. The windows contained an even number of magnetic-field samples, with a minimum of four samples, and each successive window was extended by one sample on each side. Only trial windows encompassing the magnetic-field samples underlying the source PVI cluster were considered. This procedure allowed the fitted structure and its parameters to be assessed over different analysis-window sizes.

For each trial window, the background was estimated from an auxiliary copy of the raw magnetic-field series. The samples inside the trial window were masked and replaced, component by component, by linear interpolation between the nearest valid samples immediately outside its two boundaries. A centered boxcar average spanning five times the trial duration was then applied to this auxiliary series. Masking and interpolation prevented the observed sharp transition from directly entering the background average. The estimated background was subtracted from the original magnetic-field measurements, resulting in detrended fields.

The detrended magnetic field was used to construct a hybrid LMN coordinate system \citep[e.g.,][]{Eriksson2024,Phan2024} separately for each trial window. We defined two external intervals immediately before and after the trial window, each containing \(N_{\mathrm{edge}} = 0.30N_{\mathrm{trial}}\) samples, where \(N_{\mathrm{trial}}\) is the number of magnetic-field samples in the trial window. These relatively short external intervals were used to reduce the influence of neighboring magnetic structures. Minimum variance analysis (MVA) was applied to the entire continuous window spanning the leading external interval, the trial window, and the trailing external interval \citep{Sonnerup1998}. The eigenvector corresponding to the largest eigenvalue of the magnetic-field covariance matrix provided the maximum-variance direction, \(\mathbf{L}_{\mathrm{MVA}}\). The mean detrended magnetic-field vectors in the leading and trailing external intervals, \(\mathbf{B}_{1,det}\) and \(\mathbf{B}_{2,det}\), were used to determine the magnetic-coplanarity normal:

\begin{equation}\mathbf{N} = \frac{\mathbf{B}_{1,det} \times \mathbf{B}_{2,det}}{\left| \mathbf{B}_{1,det} \times \mathbf{B}_{2,det} \right|}.\end{equation}
The hybrid tangential axes were then defined by

\begin{equation}\mathbf{M} = \frac{\mathbf{N} \times \mathbf{L}_{\mathrm{MVA}}}{\left| \mathbf{N} \times \mathbf{L}_{\mathrm{MVA}} \right|},\quad\quad\mathbf{L} = \mathbf{M} \times \mathbf{N}.\end{equation}
Thus, \(\mathbf{L}\) is the normalized projection of the maximum-variance direction onto the plane perpendicular to the coplanarity normal.

The detrended magnetic field within each trial window was then transformed into this trial window-specific hybrid LMN coordinate system. Assuming that the current sheet was convected past the spacecraft, the signed relative velocity along the local normal direction \(V_{\mathrm{rel},N}\) was calculated by subtracting the spacecraft velocity from the solar wind velocity and projecting the resulting relative velocity vector onto \(\mathbf{N}\), that is, \(V_{\mathrm{rel},N} = \left( \mathbf{V}_{\mathrm{SW}} - \mathbf{V}_{\mathrm{SC}} \right) \cdot \mathbf{N}\), where \(\mathbf{V}_{\mathrm{SW}}\) and \(\mathbf{V}_{\mathrm{SC}}\) are the solar wind and spacecraft velocity vectors, respectively. Using Ampère's law under the one-dimensional current-sheet assumption, the spatial derivatives along the normal direction were converted into temporal derivatives using \(\frac{\partial}{\partial N} = - \frac{1}{V_{\mathrm{rel},N}}\frac{d}{dt}\). The M- and L-component current densities were then estimated from the detrended tangential magnetic-field components as \(J_{M}(t) = - \left( 1/\mu_{0}V_{\mathrm{rel},N} \right)\left( dB_{L}/dt \right)\) and \(J_{L}(t) = \left( 1/\mu_{0}V_{\mathrm{rel},N} \right)\left( dB_{M}/dt \right)\), respectively. The sign of \(V_{\mathrm{rel},N}\) was retained in both calculations.

For each trial window, the time series of the detrended \(B_{L}\) component and the corresponding \(J_{M}\) were fitted simultaneously with the one-dimensional Harris-sheet forms \citep{Harris1962}, \(B_{L} = B_{0} + A_{B}\tanh\left( \left( t - t_{0} \right)/\tau \right)\) and \(J_{M}(t) = J_{0} + A_{J}\operatorname{sech}^{2}\left( \left( t - t_{0} \right)/\tau \right)\). Only trial windows containing at least eight valid samples were used for the simultaneous fitting. The two profiles shared the center time \(t_{0}\) and temporal scale \(\tau\), while the offsets \(B_{0}\) and \(J_{0}\) and amplitudes \(A_{B}\) and \(A_{J}\) were fitted independently. The fitted center \(t_{0}\) was constrained to the time interval spanned by the magnetic-field samples underlying the source PVI cluster. The fitted asymptotic magnetic-field change was defined as \(\Delta B_{L} = 2\left| A_{B} \right|\) and was used in the trial-to-trial stability assessment. In the statistical analysis below, \(\left| J_{M} \right|\) denotes the absolute fitted current amplitude \(\left| A_{J} \right|\). The residuals of \(B_{L}\) and \(J_{M}\) were normalized by their respective data scales and combined into a single residual vector, and a soft-\(L_{1}\) loss function was used in the optimization. The Harris sheet half-thickness was calculated as \(L = \left| V_{\mathrm{rel},N} \right|\tau\), and thus \(2L\) corresponds to the full thickness.

The agreement between the observed and fitted profiles was evaluated using the normalized root-mean-square error (NRMSE). The NRMSE was defined as the root-mean-square fitting error divided by the fitted magnetic-field change \(2\left| A_{B} \right|\) for \(B_{L}\), and by the fitted current amplitude \(\left| A_{J} \right|\) for \(J_{M}\). Trials were required to have NRMSE values no greater than 0.15 and 0.20, respectively. We then examined the consistency of the fitted parameters across consecutive qualified trial windows. A group of four consecutive qualified trial windows was considered stable when the coefficients of variation of \(\tau\), \(L\), and \(\Delta B_{L}\) did not exceed 0.20, and the maximum acute angle between the individual normal axes and their mean axis did not exceed 15$^\circ$. Overlapping intervals satisfying these conditions were merged and tested again over the full connected interval. If a merged interval failed the stability criteria, its longest contiguous subset of qualified trials satisfying the same criteria was retained. One representative ion inertial length, \(d_{i}\), was calculated from the mean proton density within each parent HCS and used to normalize the fitted thicknesses of the structures in that crossing. When more than one stable branch was found for the same candidate family, the representative branch was selected using the normalized fitting score

\begin{equation}S = \left\lbrack \frac{1}{2}\left\{ \left( \frac{\mathrm{NRMSE}_{B_{L}}}{0.15} \right)^{2} + \left( \frac{\mathrm{NRMSE}_{J_{M}}}{0.20} \right)^{2} \right\} \right\rbrack^{1/2}.\end{equation}

For each branch, the score was calculated from the median values of \(\mathrm{NRMSE}_{B_{L}}\) and \(\mathrm{NRMSE}_{J_{M}}\) within that branch. The branch with the lowest score was selected. Within that branch, the trial window with the lowest \(S\) was retained as the representative CS. Duplicated representatives from overlapping candidate families were subsequently removed.

\begin{figure}[!t]
\centering
\includegraphics[width=\columnwidth]{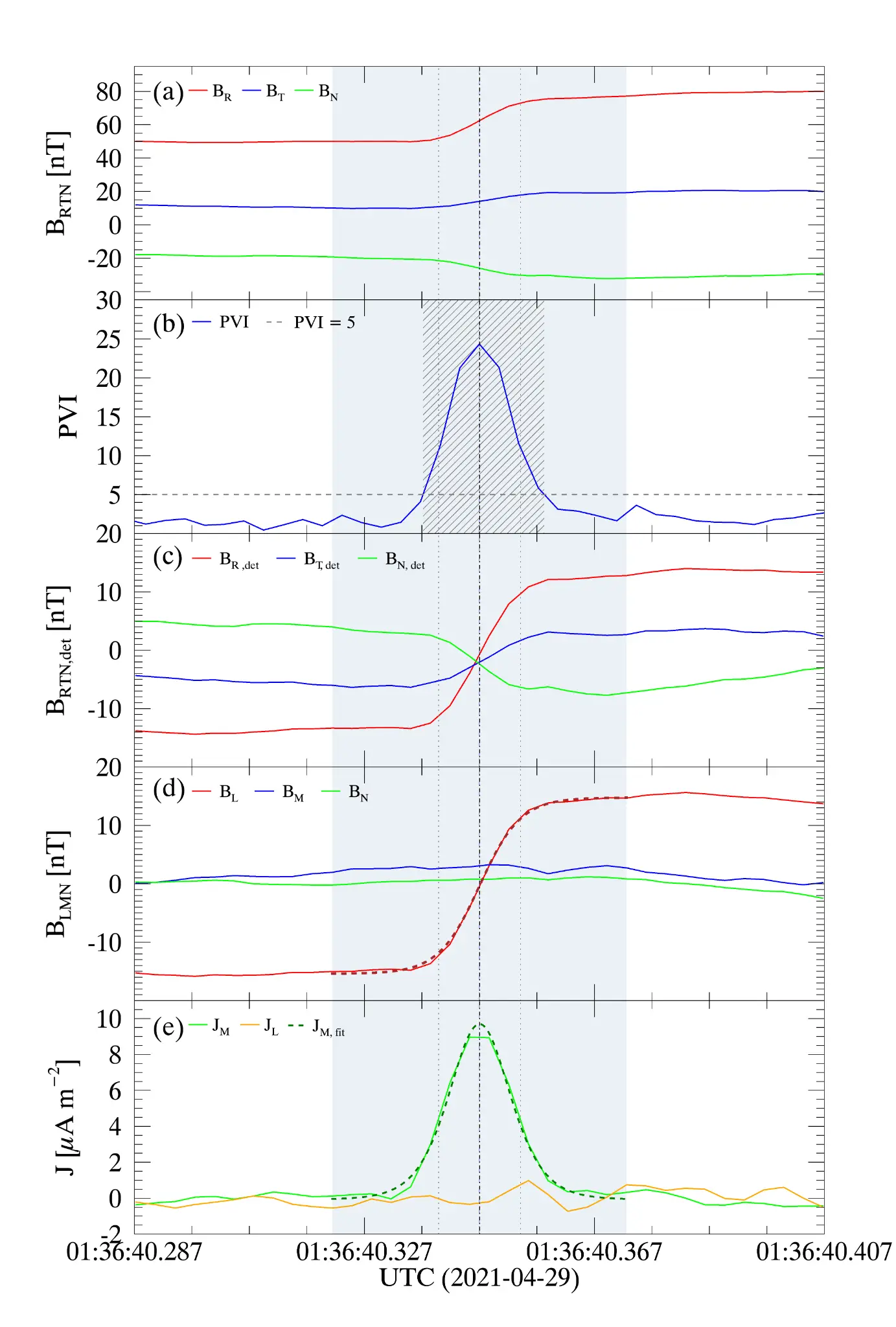}
\caption{Example of the identification and fitting procedure for one representative ICS. (a) Original magnetic-field components in RTN coordinates. (b) PVI profile used to identify the candidate magnetic transition, where the horizontal dashed line indicates the adopted threshold PVI = 5 and the hatched region marks the contiguous PVI $>$ 5 cluster. (c) Detrended magnetic-field components in RTN coordinates. (d) Detrended magnetic-field components in the trial-specific hybrid LMN coordinate system, together with the Harris-sheet fit to \(B_{L}\) (dashed curve). (e) Current-density components \(J_{M}\) and \(J_{L}\), together with the simultaneous Harris-sheet fit to \(J_{M}\) (dashed curve). The light-blue shaded interval indicates the selected representative trial, and the central vertical dashed line marks the PVI seed position.}
\label{Fig2}
\end{figure}

Figure~\ref{Fig2} shows an example of the identification and fitting procedure for one representative ICS. The figure compares the original RTN magnetic field, PVI, detrended RTN and hybrid-LMN magnetic fields, and the corresponding current-density profiles. The Harris-sheet fits to \(B_{L}\) and \(J_{M}\) are also shown. Based on the selection procedure above, we finally identified a total of 1,964 ICSs.

\begin{table*}[!t]
\centering
\caption{Summary statistics for the identified ICS catalog.}
\label{Tab2}
\begin{tabular}{ccccc}
\hline\hline
HCS & \shortstack{HCS duration\\{[min]}} & ICS count & \shortstack{Detection rate\\{[min$^{-1}$]}} & \shortstack{Summed fitted-duration\\fraction [\%]} \\
\hline
1 & 57.00 & 585 & 10.3 & 0.3 \\
2 & 13.50 & 170 & 12.6 & 0.5 \\
3 & 83.50 & 1,035 & 12.4 & 0.5 \\
4 & 6.75 & 67 & 9.9 & 0.6 \\
5 & 12.50 & 107 & 8.6 & 0.2 \\
All & 173.25 & 1,964 & 11.3 & 0.4 \\
\hline
\end{tabular}
\end{table*}

\subsection{Statistical properties of the identified ICSs}\label{sec:3.2}

Table~\ref{Tab2} summarizes the number of identified ICSs, detection rate, and summed fitted-duration fraction for each parent HCS. The detection rate is defined as the number of identified ICSs divided by the corresponding HCS crossing duration, while the summed fitted-duration fraction is the sum of the fitted \(2\tau\) crossing durations divided by the parent-HCS duration. We show results for the individual HCSs as well as for all identified ICSs combined from the five HCSs wherever appropriate. The number of identified ICSs ranges broadly from 67 to 1,035, with HCS-1 and HCS-3 together providing 82.5\% of the total events. Therefore, statistics obtained by combining all ICSs are influenced more strongly by these two HCSs. Nevertheless, the corresponding detection rates differ little among the five HCSs and fall within a reasonably narrow range of 8.6 to 12.6 min$^{-1}$. The total duration of the five parent HCSs is 173.25 min, giving an overall average detection rate of 11.3 min$^{-1}$. The summed fitted crossing duration is 42.46 s, corresponding to 0.4\% of the combined parent-HCS observing time.

\begin{figure}[!t]
\centering
\includegraphics[width=\columnwidth]{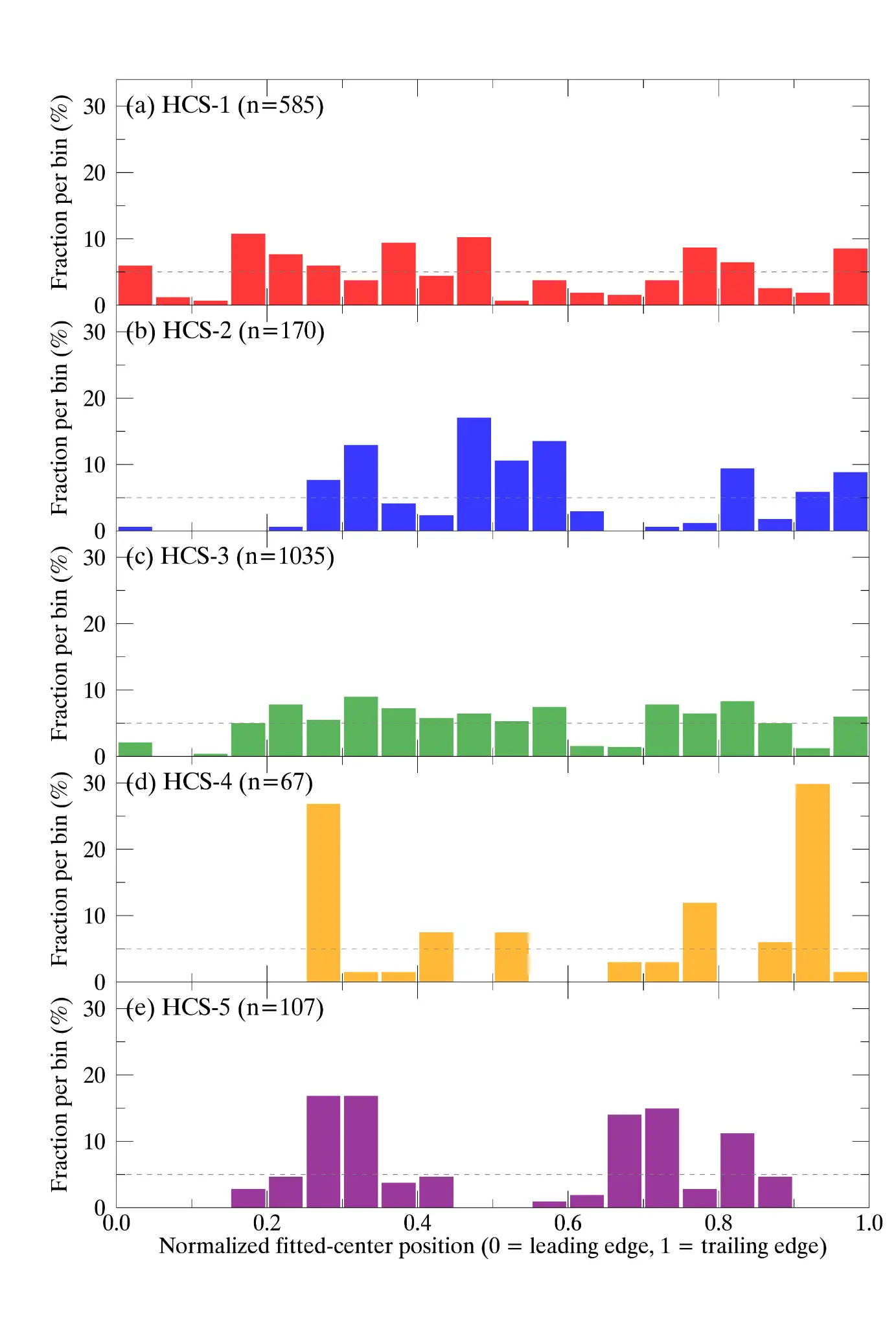}
\caption{Distributions of the normalized fitted-center positions of the identified ICSs within (a) HCS-1, (b) HCS-2, (c) HCS-3, (d) HCS-4, and (e) HCS-5. Positions 0 and 1 correspond to the leading and trailing edges of each parent HCS, respectively. Each 0.05-wide bin shows the fraction of identified ICSs within the corresponding HCS. The horizontal dashed line indicates the 5\% fraction per bin expected for a uniform distribution. The number of ICSs in each HCS is given in each panel.}
\label{Fig3}
\end{figure}

Figure~\ref{Fig3} shows the positions of the ICSs relative to the edges of each HCS. The position is expressed by a normalized distance from the leading edge of each HCS, \(s = \left( t_{\mathrm{ICS}} - t_{\mathrm{lead}} \right)/\left( t_{\mathrm{trail}} - t_{\mathrm{lead}} \right)\), where \(s = 0\) and \(1\) correspond to the leading and trailing HCS edges, respectively. This normalized distance represents the observed position along each spacecraft crossing and does not provide a common three-dimensional spatial coordinate among different HCSs. The ICSs are distributed over broad portions of the crossings, but the distributions differ among the HCSs. No common preferred position is found across the five HCSs. Thus, the local organization of the embedded ICSs depends on the individual parent HCS.

\begin{figure*}[!t]
\centering
\includegraphics[width=\textwidth]{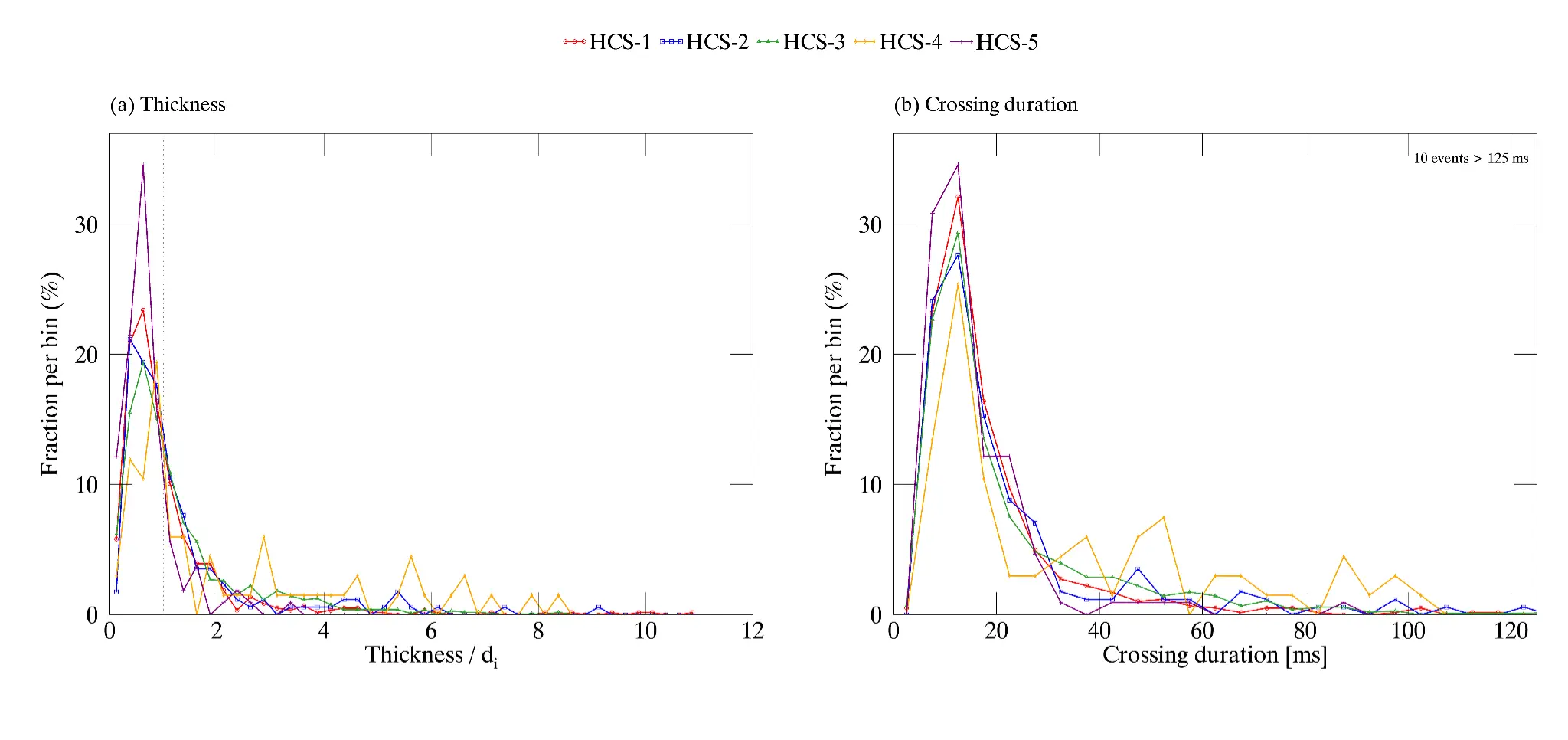}
\caption{Distributions of (a) normalized Harris-sheet thickness, \(2L/d_{i}\), and (b) fitted crossing duration, \(2\tau\), for the identified ICSs within the five parent HCSs (distinguished by different colors). Each distribution is normalized separately within its parent HCS. Bin widths are 0.25 in \(2L/d_{i}\) and 5 ms in \(2\tau\). The duration axis in panel (b) is truncated near the combined 99.5th percentile for readability, and ten ICSs with \(2\tau\) $>$ 125 ms lie outside the displayed range. The vertical dotted line in panel (a) marks \(\frac{2L}{d_{i}} = 1\).}
\label{Fig4}
\end{figure*}

Figure~\ref{Fig4} shows the fitted ICS thickness, \(2L/d_{i}\), and fitted crossing duration, \(2\tau\). Here, \(2\tau\) represents the spacecraft crossing time of the fitted Harris-sheet structure, not its physical lifetime. In panel (a), the ICS thickness distributions within the individual HCSs show their largest concentration around or slightly below unity. That is, the thickness distribution clusters near the ion kinetic scale and decreases rapidly toward larger thicknesses. The median \(2L/d_{i}\) of ICSs ranges from 0.595 to 1.231 for the individual HCSs, and is 0.82 for all identified ICSs combined. The ICS duration distributions in panel (b) are similarly consistent among the five HCSs. While the median ICS duration within each parent HCS ranges from 12.39 to 22.56 ms, it is 14.13 ms for all identified ICSs combined.

\begin{figure*}[!t]
\centering
\includegraphics[width=\textwidth]{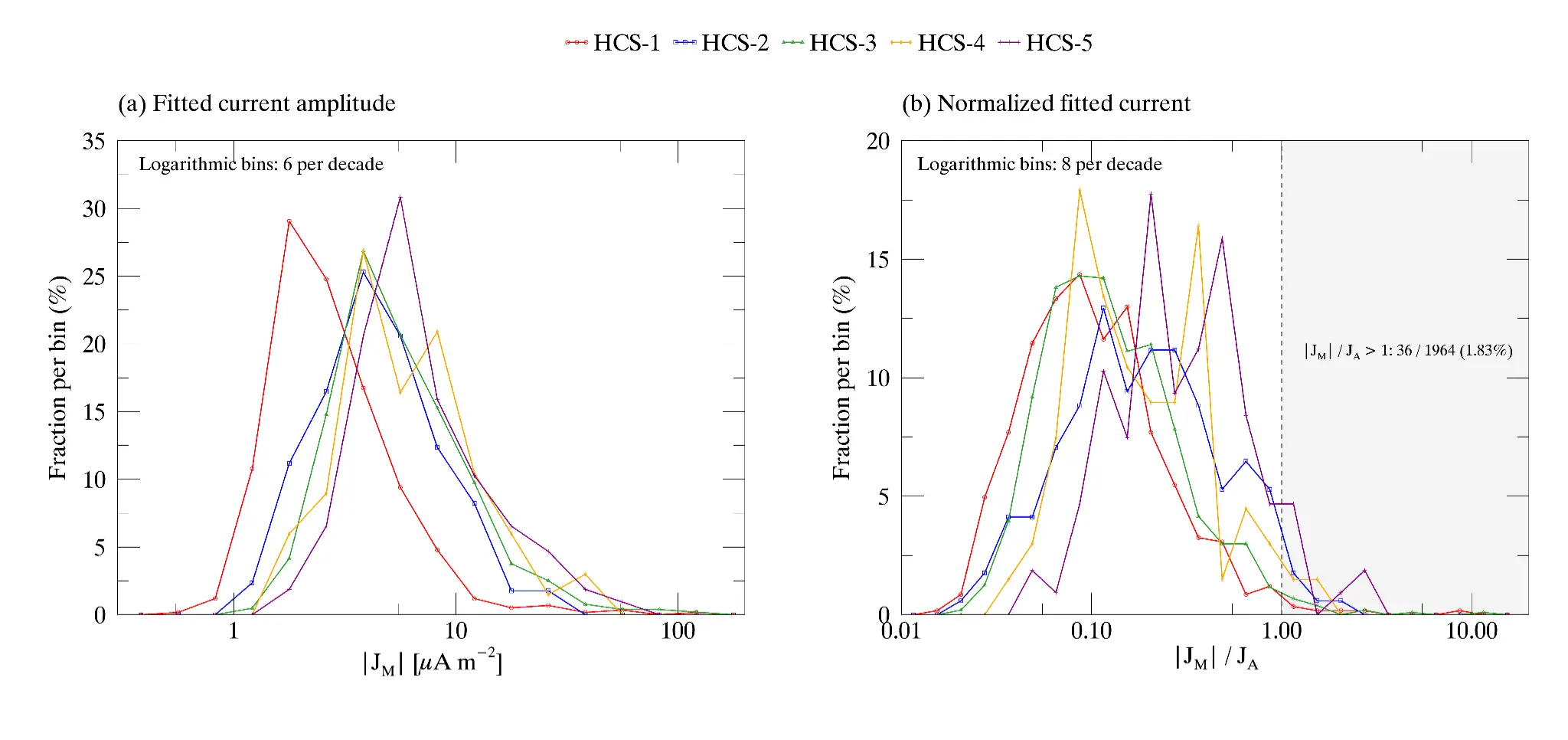}
\caption{Distributions of (a) the absolute fitted M-component current density amplitude, \(\left| J_{M} \right|\), and (b) the normalized current density amplitude, \(\left| J_{M} \right|/J_{A}\), for the five parent HCSs. Logarithmic bins are normalized separately within each parent HCS. The dashed vertical line in panel (b) marks \(\left| J_{M} \right|/J_{A} = 1\).}
\label{Fig5}
\end{figure*}

Figure~\ref{Fig5} shows the fitted M-component current density amplitude \(\left| J_{M} \right|\) and its ratio to the Alfvén current density \(J_{A} = en_{p}V_{A}\), which has been used as a reference in previous kinetic-scale current-sheet studies \citep{Vasko2022,Lotekar2022}. For each representative ICS, we calculated $B_{\rm ref}=(|\overline{\mathbf{B}}_{1,\rm raw}|+
|\overline{\mathbf{B}}_{2,\rm raw}|)/2$
and
$V_A=B_{\rm ref}/\sqrt{\mu_0 m_p n_p}$, where \({\overline{\mathbf{B}}}_{1,raw}\) and \({\overline{\mathbf{B}}}_{2,raw}\) are the mean magnetic-field vectors in two external intervals defined for the representative trial in Section~\ref{sec:3.1}. The proton density \(n_{p}\) was taken from the median valid density within $\pm$30 s of the PVI seed. For all identified ICSs combined, the median \(\left| J_{M} \right|\) is \(\sim 4.2\ \mu\mathrm{A}\,\mathrm{m}^{-2}\) and the median \(\left| J_{M} \right|/J_{A}\) is $\sim$0.1. Clearly, most identified ICSs have \(\left| J_{M} \right|/J_{A} < 1\); only 36 of the 1,964 ICSs (1.83\%) have \(\left| J_{M} \right|/J_{A} > 1\). Because the plasma measurements cannot resolve the density variation inside a millisecond-scale ICS, \(J_{A}\) is used only as a reference current-density scale and is not used as an identification or reconnection criterion.

\begin{figure*}[!t]
\centering
\includegraphics[width=\textwidth]{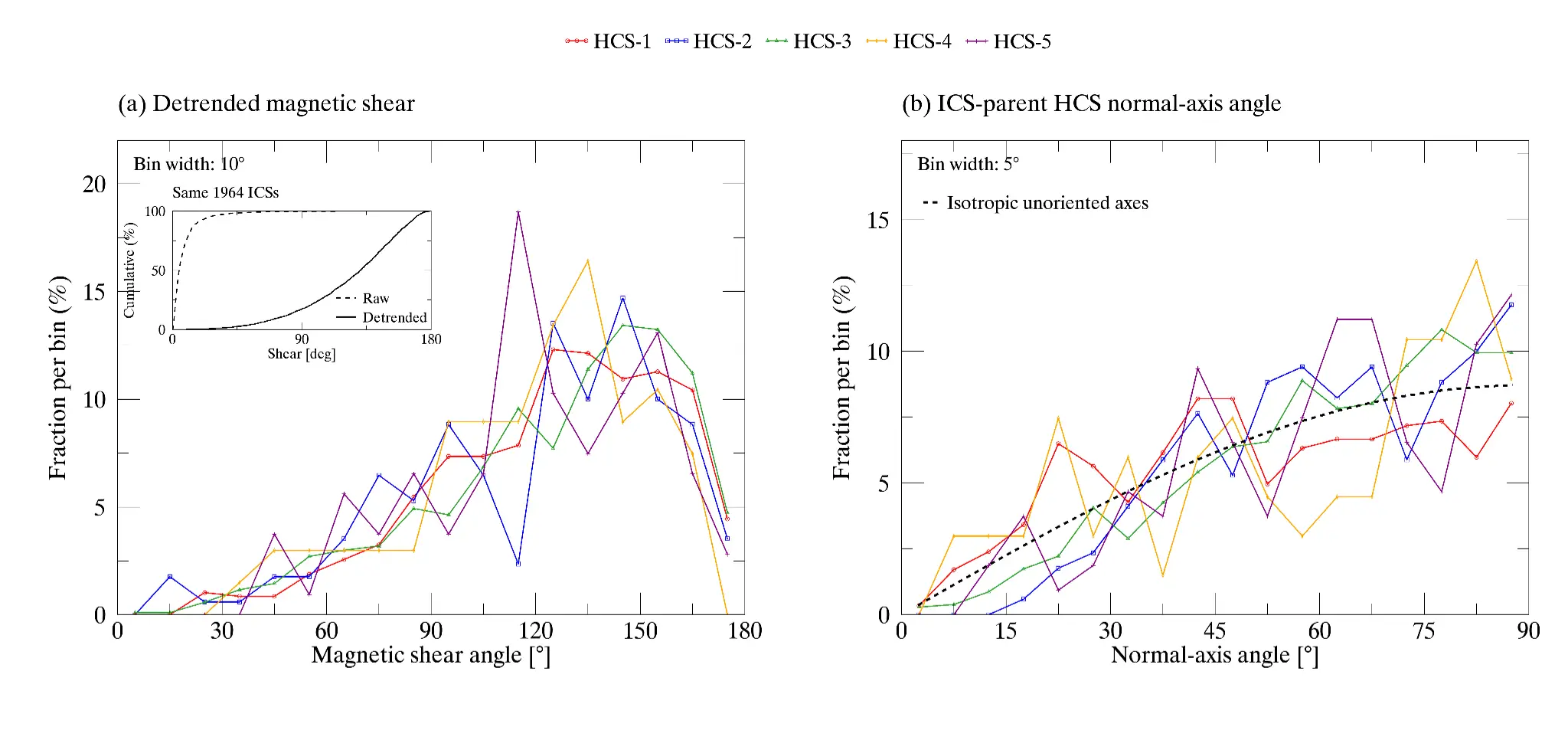}
\caption{Distributions of (a) the magnetic shear angle calculated from the detrended local edge fields and (b) the acute angle between the ICS and parent-HCS normal axes. Each color represents one parent HCS. The inset in panel (a) compares the cumulative shear distributions calculated from the raw (dashed) and detrended (solid) edge fields for the same 1,964 representative ICSs, using identical external averaging intervals. The dashed curve in panel (b) shows the \(\sin\theta\) reference expected for an isotropic distribution of three-dimensional axes. The opposite normal directions of ICSs are treated as equivalent.}
\label{Fig6}
\end{figure*}

Figure~\ref{Fig6}(a) shows the magnetic shear calculated from the detrended local edge fields. The combined median is \({130.9}^{\circ}\), while the median values for the individual HCSs range from \({120.3}^{\circ}\) to \({133.3}^{\circ}\). The inset compares the cumulative shear distributions between the raw and detrended magnetic fields for the same 1,964 ICSs. For the raw field case, we used the same representative trial windows and external averaging intervals. The detrended shear therefore characterizes the residual magnetic field relative to the estimated background and should not be interpreted as the rotation of the original total magnetic field.

Figure~\ref{Fig6}(b) shows the acute angle between the ICS and parent-HCS normal axes, ranging from \(0^{\circ}\) to \({90}^{\circ}\). Although the distributions differ among the individual HCSs, the combined distribution shows a broad trend similar to the isotropic-axis reference, with a median angle of \({61.3}^{\circ}\). It is interesting to note that, for isotropically distributed unoriented three-dimensional axes, the expected angular probability density is proportional to \(\sin\theta\) over \(0^{\circ} \leq \theta \leq 90^{\circ}\), with a median of \(60^{\circ}\), as shown by the dashed curve for reference. The observed median of the acute angle distributions is close to this geometric reference, although deviations among individual HCSs are nonnegligible. Overall, the combined distribution shows no strong common preference for alignment with the parent-HCS normal.

\section{Discussion}\label{sec:4}

\subsection{Ion-scale thickness as a physical scale}\label{sec:4.1}

\begin{figure}[!t]
\centering
\includegraphics[width=\columnwidth]{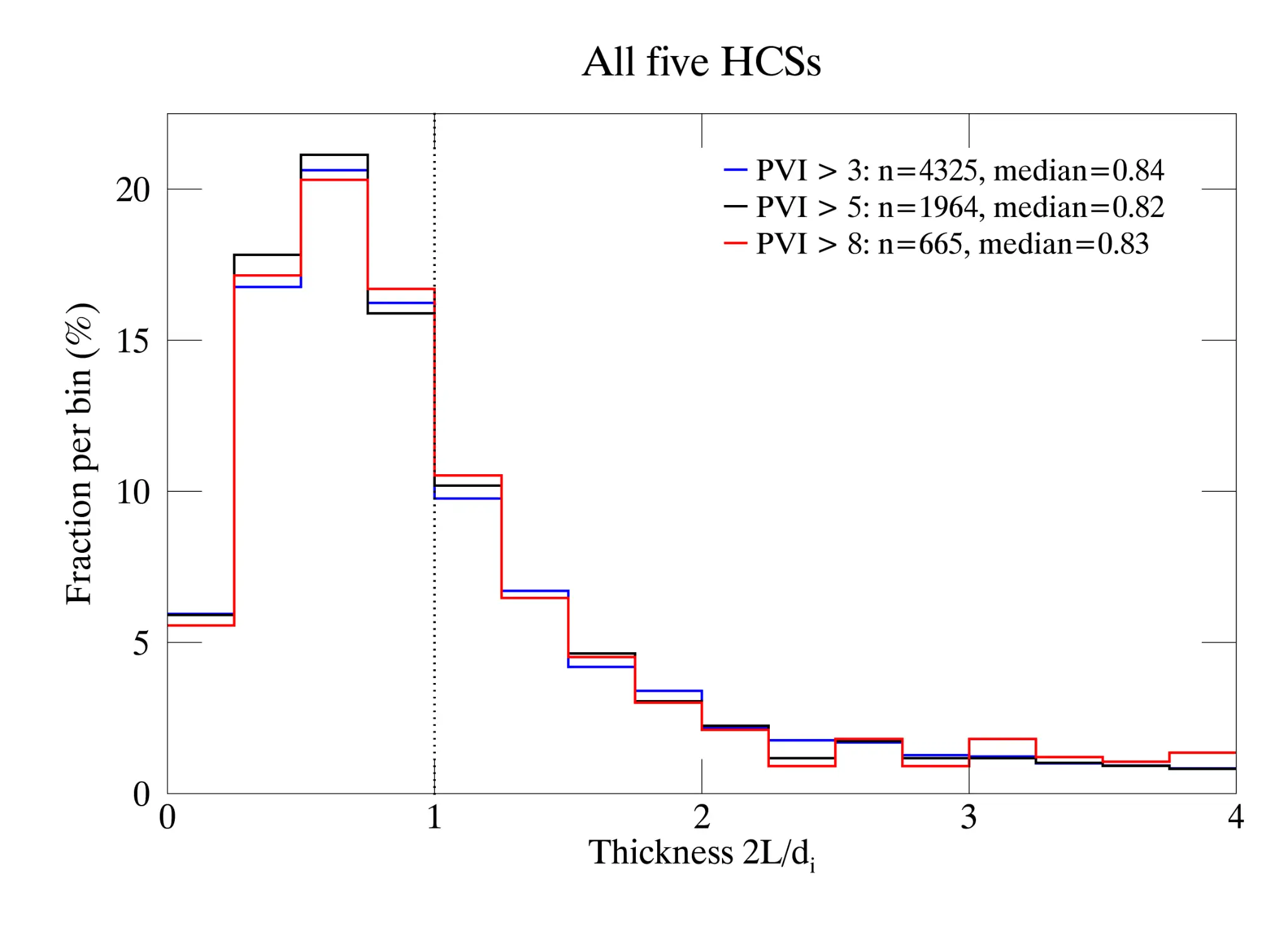}
\caption{Distributions of normalized Harris-sheet thickness, \(2L/d_i\), for ICSs identified using three different PVI thresholds (PVI $>$ 3, 5, and 8). Each distribution includes ICSs from all five parent HCSs and is normalized by its respective total event count, $n$. Only the range $0\leq 2L/d_i\leq 4$ is displayed.}
\label{Fig7}
\end{figure}

As shown in Figure~\ref{Fig4}, the identified ICS thicknesses are concentrated near \(d_{i}\), with a combined median of 0.82\(d_{i}\). The occurrence frequency decreases rapidly toward larger thicknesses. This characteristic distribution remains largely unchanged when different PVI thresholds are applied, as demonstrated in Figure~\ref{Fig7}, which compares the ICS thickness distributions obtained using PVI thresholds of 3, 5, and 8. Therefore, the thickness distribution is not simply an artifact of a particular PVI threshold. The pronounced concentration at ion scales indicates that kinetic-scale structures are an important component of the internal structure of HCSs, potentially linking the large-scale HCS configuration to local kinetic processes. A concentration of thin CSs at scales of a few proton inertial lengths has also been reported in broader solar-wind surveys \citep{Vasko2022,Lotekar2022}. However, these studies employed different CS identification criteria and thickness conventions and, more importantly, did not specifically investigate ICSs embedded within HCSs.

\subsection{High occurrence rate with low temporal occupancy: Possible intermittency}\label{sec:4.2}

The identified ICSs are numerous, with a mean detection rate of 11.3 min$^{-1}$. However, their cumulative crossing durations account for only a small fraction ($\sim$0.4\%) of the total parent-HCS crossing time. This combination of a high occurrence rate and very low temporal occupancy suggests that ICSs occur as highly localized, intermittent structures within the parent HCSs. Such behavior is consistent with the intermittent small-scale CSs commonly observed in solar-wind turbulence \citep[e.g.,][]{Greco2008,Perri2012,Osman2012,Franci2015}.

\subsection{Orientations of ICSs relative to their parent HCSs}\label{sec:4.3}

As shown in Figure~\ref{Fig6}, the distribution of angles between the ICS and parent-HCS normal axes is broadly consistent with that expected for an isotropic distribution of unoriented three-dimensional axes. The individual HCSs, however, show event-to-event deviations to some extent in their angular distributions, suggesting that the combined distribution over the five HCSs may represent a mixture of event-specific populations that are not necessarily fully isotropic. Nevertheless, the results indicate that there is no strong preferential alignment between the ICSs and their parent HCSs. This suggests that the ICSs are not simply thinner, parallel sublayers of a smooth, planar HCS. Rather, HCSs possess a complex three-dimensional internal structure, extending beyond simple fragmentation into approximately parallel CSs. This interpretation is consistent with previous reports of complex, multiscale magnetic structures associated with near-Sun HCS crossings \citep{Eriksson2022,Phan2024,Zhuo2024}.

\subsection{Local magnetic shear and magnetic-field jumps}\label{sec:4.4}

\begin{figure}[!t]
\centering
\includegraphics[width=\columnwidth]{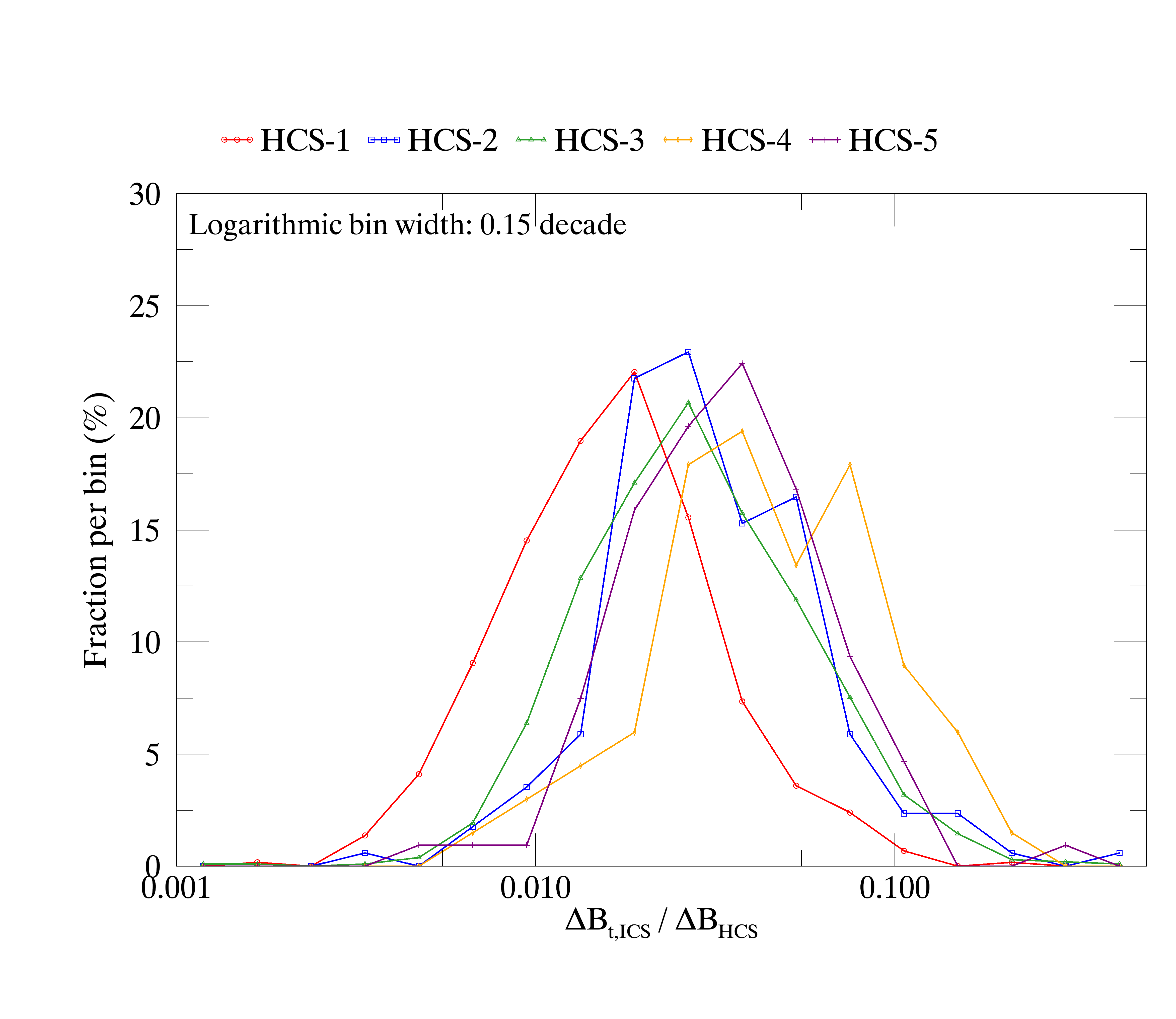}
\caption{Distributions of the ratio of tangential magnetic-field jump across each ICS to the magnetic-field jump across its parent HCS, \(\Delta B_{t,ICS}/\Delta B_{\mathrm{HCS}}\). \(\Delta B_{t,ICS}\) is calculated from the raw magnetic-field averages immediately outside the ICS intervals and the local ICS normal. \(\Delta B_{\mathrm{HCS}}\) is calculated from the pre- and post-HCS mean magnetic fields and the parent-HCS magnetic shear angle. Logarithmic bins are normalized separately within each parent HCS.}
\label{Fig8}
\end{figure}

The magnetic shear angles of the ICSs were estimated using detrended fields around each ICS, yielding a combined median of 130.9$^\circ$ for all ICSs within the five HCSs. This relatively large shear is not readily apparent from the corresponding original (undetrended) magnetic fields. The shear angles derived from the detrended fields characterize rotations of the residual magnetic field relative to the estimated background. However, such a large shear of an ICS does not necessarily imply that an individual ICS contributes substantially to the overall magnetic-field reversal across its parent HCS. Figure~\ref{Fig8} illustrates this distinction by showing the ratio of the tangential magnetic-field jump across each ICS to the magnetic-field jump across its parent HCS, \(\Delta B_{t,ICS}/\Delta B_{\mathrm{HCS}}\). Here $\Delta B_{t,\mathrm{ICS}} =
|\hat{\mathbf{n}}_{\mathrm{ICS}} \times
(\overline{\mathbf{B}}_2-\overline{\mathbf{B}}_1)|$ where \({\bar{\mathbf{B}}}_{1}\) and \({\bar{\mathbf{B}}}_{2}\) are average external fields on two sides of each ICS, and \(\Delta B_{\mathrm{HCS}} = \sqrt{B_{1}^{2} + B_{2}^{2} - 2B_{1}B_{2}\cos\theta_{\mathrm{HCS}}}\) where \(B_{1}\) and \(B_{2}\) are the mean external fields of each parent HCS and \(\theta_{\mathrm{HCS}}\) is the HCS shear angle. This ratio compares the local tangential magnetic jump of an individual ICS with the magnetic jump across its parent HCS. The median ratios for the individual HCSs are only a few percent, with a combined median of about 2.4\%. Thus, the tangential magnetic-field change across a typical ICS is small compared with the overall magnetic jump across its parent HCS. These results imply that HCSs contain complex internal magnetic structures characterized by strong local rotations at ion scales, superposed on a large-scale stronger background field configuration that maintains the overall sector-polarity reversal.

\subsection{Limitations}\label{sec:4.5}

Several limitations should be considered when interpreting the present results. First, the final sample of 1,964 ICSs was obtained from only five parent HCSs, all of which were manually verified HCS crossings exhibiting reconnection-jet flow signatures at heliocentric distances below 0.1 au. Notably, HCS-1 and HCS-3 account for 82.5\% of the identified ICSs, and therefore the statistics obtained from all ICSs combined do not give equal weight to the five parent HCSs. Nevertheless, the individual HCSs exhibit broadly similar trends in several statistical properties, including the ICS thickness, crossing duration, current density, and magnetic shear angle. The relative orientation distributions, however, show noticeable event-to-event differences, as discussed in Section~\ref{sec:4.3}.

Second, we did not construct a matched control sample of ICSs outside HCS intervals. Consequently, the present analysis cannot establish whether ICSs occur more frequently within HCSs than in the surrounding ambient solar wind.

Third, the final selection of ICSs relied on fitting a single Harris-sheet model to each candidate structure. This approach may have excluded bifurcated CSs and other more complex structures, which cannot be adequately represented by a single Harris-sheet profile. We therefore cannot assess the prevalence or contribution of such structures within the parent HCSs. Their identification and detailed morphological classification are beyond the scope of the present statistical analysis.

Finally, the finite temporal resolution of the magnetic-field measurements may affect the identification and characterization of ICSs. Specifically, the magnetic-field cadence was approximately 3.4 ms for all five HCSs, whereas the median crossing duration obtained from the Harris-model fits was 14.13 ms, corresponding to $\sim$4.1 magnetic-field sampling intervals per typical ICS crossing. Therefore, the finite temporal resolution may affect the determination of the thinnest ICSs, making it difficult to determine whether the observed turnover at the lower end of the thickness distribution in Figures~\ref{Fig4} and \ref{Fig7} reflects a genuine physical effect or an observational limitation.

\section{Conclusions}\label{sec:5}

In this study, we identified and statistically analyzed 1,964 ICSs embedded within five manually verified HCS crossings exhibiting large-scale reconnection-jet-like flow signatures, as observed by PSP at heliocentric distances of 0.068--0.078 au. The identified ICSs have a characteristic thickness close to the ion inertial length, with a median value $2L/d_i$ = 0.82, occur at a high rate of $\sim$11.3 events per minute, but occupy only a small fraction ($\sim$0.4\%) of the parent-HCS crossing intervals. Furthermore, they exhibit no strong preferential alignment with their parent HCSs, with a median angle of 61.3$^\circ$ between their respective normal axes. These findings indicate that HCSs can host numerous highly localized ICSs with low temporal occupancy and broadly distributed orientations relative to their parent HCSs, consistent with intermittent small-scale magnetic structures. The lack of strong preferential alignment suggests that the internal structure of HCSs is more complex than expected from simple fragmentation into approximately parallel current layers. The physical mechanisms responsible for the formation and evolution of these embedded ICSs remain to be investigated in future studies.

\begin{acknowledgements}

This research was supported by Basic Science Research Program through the National Research Foundation of Korea (NRF) funded by the Ministry of Education (RS-2026-25555596). This research was supported by the research grant of the Chungbuk National University in 2026. We acknowledge the NASA Parker Solar Probe Mission and SWEAP team led by Justin Kasper for use of data. The FIELDS experiment on the Parker Solar Probe spacecraft was designed and developed under NASA contract NNN06AA01C.
\end{acknowledgements}

\bibliographystyle{aa}
\bibliography{ref}

\end{document}